# Curatorial Friction: Japanese Procedural Curation and Cultural Heritage Retrieval across Indeterminate Environments to Reciprocal Archives

Joshua Nijiati Alimujiang (École Polytechnique and Sony Computer Science Laboratories, Paris)

## Abstract

Critiques of generative curation tend to locate the problem in training sets, model weights and embedding spaces, a framing that can obscure situated, non-Anglophone histories of procedural curation. Turning the unit of analysis from the generative model to the curatorial *dispositif*, this study traces two Japanese protocols that, decades before embedding spaces, treated exhibitions and archives as rule-driven couplings of humans and machines. The first, "environmental coupling," spans *From Space to Environment* (1966) to *Electromagica '69*, where Katsuhiro Yamaguchi, the Environment Society, and the Computer Technique Group staged exhibitions whose states depended on visitors and procedural transformations. The second, "reciprocal archiving," is exemplified by the NTT InterCommunication Center and the Yamaguchi Center for Arts and Media; both provide open-licensed tools and recordings alongside artworks, a practice mirrored in the user-defined curation formats of Japanese digital humanities. Contrasted with Japan Search's multimodal retrieval and with Japanese CLIP models trained on translated English captions, these curatorial models indicate where the flattening critique holds in metadata terminology and allusive genres such as *mitate-e,* and where it overreaches by conflating a fixed model with a living practice. The study proposes a framework of "curatorial friction," grounded in non-alignment indices and versioned curation ledgers.

## 1. Introduction: Relocating the Object of Critique

### *1.1. An impasse between two discourses*

Museums and archives that adopt multimodal models, which link images and text in a shared vector space, largely describe them in one of two discourses. Institutional documentation presents similarity search and automatic tagging as access infrastructure that compensates for the limits of catalog language. Critics counter that training sets embed hidden taxonomies and exclusions (Crawford and Paglen 2021), and that vision models impose a visual repertoire on art-historical method (Impett and Offert 2022). In both discourses, the dataset and the model serve as the primary unit of analysis.

The critical discourse, in turn, sometimes risks overlooking situated practices of its own. Lyons (2020) contested the account that *Excavating AI* gave of the Japanese Female Facial Expression (JAFFE) dataset, arguing that the essay misdescribed how the images were produced while its companion exhibition displayed more than a hundred of them. Such critiques can inadvertently obscure situated, non-Anglophone research records. These tensions suggest looking beyond isolated models or datasets. Extending Foucault, Agamben (2009) describes the apparatus, or *dispositif*, as a heterogeneous network with the capacity to capture and orient the gestures and conduct of living beings. Read through that lens, generative curation can be understood as a network that joins protocols, institutions, trained models and the visitors whose actions feed back into it, one whose behavior depends on the record of those exchanges as much as on any single component. Taking this *dispositif* as its unit of analysis, the present study traces its history through Japanese practice.

### *1.2. A contrapuntal genealogy before the embedding space*

The analysis sets two historical inflection points in counterpoint with a third, an arrangement that steps beyond a linear chronicle of computing in art. The first is the environmental and cybernetic exhibition culture of Tokyo between 1966 and 1972. The second is the institutional media-lab model of the NTT InterCommunication Center (ICC, opened 1997) and the Yamaguchi Center for Arts and Media (YCAM, opened 2003), together with the curation data structures of Japanese digital humanities. The counterpoint is the 2020s adoption of multimodal retrieval on Japanese heritage portals. In this study, the first two are examined as "proto-generative" protocols.[1]

Two cautions frame the reading. Reiko Tomii's (2016) concept of international contemporaneity treats 1960s Japanese practice as contemporaneous with practice elsewhere, neither derivative nor exceptional. The opposite risk is techno-orientalism, the habit of casting Japan as a technological other whose culture explains its machines (Roh, Huang, and Niu 2015), and Isozaki (2006) has argued that "Japan-ness" in architecture was a discourse formed through modern encounters with Europe. Terms such as *mitate* and *ma* therefore appear below as historically specific conventions with documented uses. Figure 1 outlines the structure of arguments. Methodologically, the article is a historiographical and structural analysis grounded in digitized primary sources, Japanese-language scholarship, institutional reports and open-source technical documentation. It builds on Oizumi's archival work with former members of the Computer Technique Group (CTG) (Oizumi and Ito 2013; Oizumi 2015) and on the reporting of the National Diet Library (NDL) (Aoike 2024); where its structural claims imply an empirical prediction, Section 4.2 specifies a falsifiable retrieval probe for future audits.

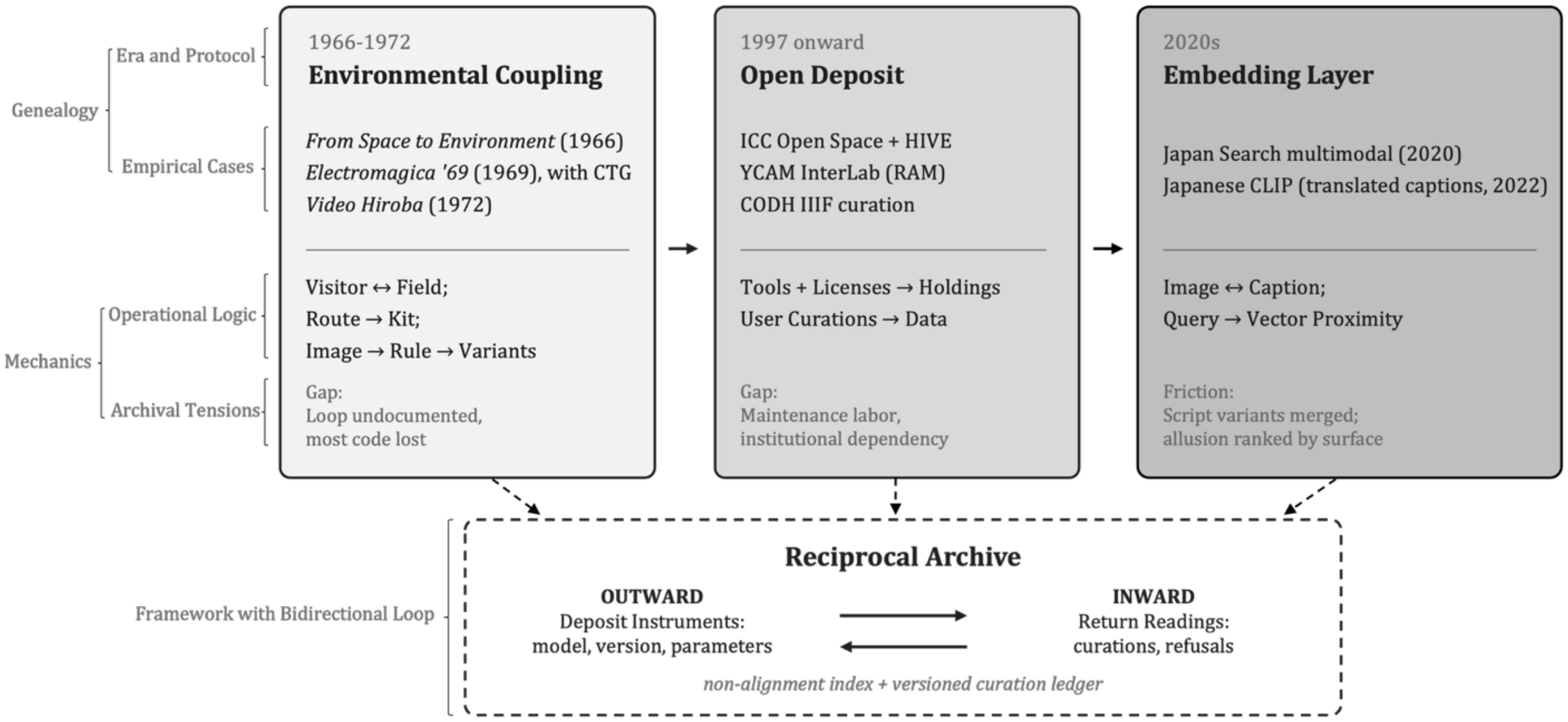

Figure 1. Two proto-generative protocols examined alongside the 2020s embedding layer, synthesized below into a reciprocal archive with a non-alignment index and a versioned curation ledger.

[1] "Proto-generative" is a term introduced in this article. The actors' own categories were *kankyō* (environment), intermedia, cybernetics and computer art; none of 1966-1972 cases described itself in terms of artificial intelligence.

## 2. Indeterminate Environments, 1966-1972

### *2.1.* Kankyō *as an exhibition protocol*

*From Space to Environment* (*Kūkan kara kankyō e*) occupied the eighth-floor gallery of the Matsuya department store in Ginza from 11 to 16 November 1966. Thirty-eight participants from painting, sculpture, design, architecture and music exhibited as the Environment Society (*Enbairamento no Kai*) (Yoshimoto 2008). Their published objective held that the stable relation between a work and a contemplating viewer had broken down and that the site of art was becoming an environment that includes its visitors (Environment Society [1966] 2012). Yoshimoto (2008) reads *kankyō* as a precursor of intermedia, a name for the indefinable zone between media. She also records the term's later drift. By Expo '70, *kankyō* had acquired technological connotations that bound it to corporate and state spectacle.

That drift marks a first critical tension in this genealogy. The protocol that dissolved the static object also proved readily absorbed into pavilions whose sponsors valued responsiveness as a demonstration of products, and Tomii (2016) locates the decade's more radical work far from such centers. A curatorial reading attentive to this drift holds both dynamics in view. Environmental coupling expanded what an exhibition could be, even as it remained commercially intelligible from the outset.

Katsuhiro Yamaguchi, a member of the Environment Society, consolidated the idea in *Futeikei bijutsu-ron* (1967), a largely pictorial volume whose title proposes "non-fixed form" (*futeikei*) as a category for art (Yamaguchi 1967). The concept has two theoretical neighbors. Gordon Pask's "aesthetically potent environment" must offer enough variety to sustain novelty and respond to a participant in something like conversation (Pask 1971). Gilbert Simondon located the perfection of a machine in a margin of indeterminacy that keeps it sensitive to outside information, allowing coupling with people and machines (Simondon [1958] 2017). Yamaguchi's *futeikei* can be read alongside Simondon, and the work is conceived to remain incomplete until coupled.

### *2.2.* Electromagica '69 *and the Computer Technique Group*

*Electromagica '69: International Psytech Art*, held at the Sony Building in Ginza the year before Expo '70, brought together about fifteen artists and groups from Japan and abroad, among them Nicolas Schöffer and CTG. Yamaguchi proposed a "three-dimensional magazine" (3DM) that turned the building into a magazine without printed form, using more than a hundred strobe lights mounted on its facade. A special May 1969 issue of *Bijutsu Techō*, titled *Ningen to tekunorojī* (Humans and Technology), served as catalog and functioned as a second exhibition in print (Harada 2023).

In curatorial terms, the exhibition can be read as a protocol for distributing content across a corporate facade, a showroom and a magazine, each with its own public and timing, the kind of operation now discussed under the heading of generative curation. Yamaguchi's later account complicates that authorship. Interviewed in 2010, he stated that *Electromagica* "was ultimately conceived by Sony," which planned and paid for it as a substitute for the expo pavilion it lacked, and he described a single route leading visitors from entrance to exit (Yamaguchi 2013). While the format was distributed across media, visitor circulation remained largely shaped by the sponsor's commercial venue.

Founded in December 1966 around Masao Kohmura and Haruki Tsuchiya as a "brain-action group" examining human-machine relations (Oizumi 2015), the Computer Technique Group supplied the procedural component. On an IBM 7090 with a CalComp plotter, it derived images from figurative motifs through geometric transformation and interpolation (Oizumi and Ito 2013). *Return to Square* turns a square into a woman's profile and back; *Deformation of Sharaku* subjects an image associated with the *ukiyo-e* designer Sharaku to geometric deformation. Shown at *Cybernetic Serendipity* in London in 1968, the work later supplied, as *Return to Square B*, the cover illustration of Jasia Reichardt's anthology *Cybernetics, Art and Ideas*, which reprinted Pask's essay (Reichardt 1971). The group dissolved in autumn 1969. CTG's outputs were mostly plotter drawings and short films; its curatorial relevance lies largely in rules that turn a found image into a family of variants, while the broader coupling emerged through the exhibition framing around them.

### *2.3. Coupling and the frozen model*

In 1969 the indeterminacy of *Electromagica* resided primarily in the loop. The strobes ran on circuits and the FORTRAN programs were deterministic; what varied was pedestrian traffic past the facade and the encounter between visitors and procedural images inside.

Yamaguchi located the limit of that ensemble in communication. Of his Expo '70 work he recalled that "there wasn't any communication between the expo audience and me," and he traced his subsequent turn to video to that experience (Yamaguchi 2013). In 1972 he co-founded Video Hiroba and moderated a round-table published as "Communication, Not Expression: Do-It-Yourself Kit" (Yamaguchi [1972] 2012). Read together, these statements suggest a move from a route framed by a sponsor toward a kit operated by participants, an early response to the question of who operates a responsive system. Very little of that loop was archived. Of the four CTG works that Oizumi and Ito (2013) reconstructed, programs and data survive only for the *Kennedy* series. Their Processing reconstructions rebuild the procedures from surviving documents and interviews, leaving large parts of the interactive dynamics unrecorded.

## 3. Reciprocal Archives, 1997 Onward

### *3.1. From exhibition to institutional laboratory*

Media-art institutions with ongoing archival mandates did not yet exist for such early experiments from the period 1966–1972. NTT opened ICC in Tokyo in 1997 to mark the centenary of telephone service in Japan. Since 2006 its *Open Space* program has joined the gallery to the HIVE video archive in a free exhibition renewed each year (NTT InterCommunication Center 2012), and HIVE's online counterpart publishes recordings, many under Creative Commons licenses. *Open Space* runs continuously, renewing each fiscal year, keeping its own display record and setting aside days for maintenance. YCAM opened in November 2003 with an in-house research and development team, YCAM InterLab, and its annual reporting sets the conventional facility built for display and preservation against the production-and-collaboration model it pursues (Yamaguchi Center for Arts and Media 2014).

Yet these institutional models carry their own curatorial tensions. Embedded respectively within a corporate cultural initiative and a municipal arts framework, ICC and YCAM operate under institutional mandates that shape how open-ended experimentation is sustained. Japanese media art has also drawn international criticism for an affirmative stance toward technology, a reception

Kusahara (2007) addresses by situating "device art" within Japanese traditions of play and tool appreciation, contextualizing that affirmation without fully dissolving it.

### *3.2. The curator as instrument-builder: YCAM InterLab*

YCAM's collaboration with the dancer Yoko Ando of The Forsythe Company, *Reactor for Awareness in Motion* (RAM), began in 2010. It produced RAMDanceToolkit, an openFrameworks environment for programming "scenes" that respond to a dancer's captured motion, and the low-cost MOTIONER motion-capture system. Both were released as open-source software on GitHub, the toolkit under the Apache License 2.0 and its documentation under CC BY-SA 4.0 (YCAM InterLab 2013).

In this project, YCAM's curatorial work extended to an instrument and its conditions of reuse. The performance *Dividual Plays* (2015) is one output; the rerunnable toolkit and manuals are another, designed to outlast the performance. The curatorial role here approaches that of a system designer, and the rigor of research-creation becomes concrete in version control and public documentation, with explicit licenses naming contributors.

Open release, however, does not by itself guarantee durability. A toolkit tied to one openFrameworks version ages as its dependencies change, and repositories need maintainers. Rinehart and Ippolito (2014) argue that variable media survive through managed change by migration, emulation or reinterpretation, which makes the archive a practice of continuing decisions. Ernst (2013) presses further, arguing that digital memory exists only while it is being processed, which renders an archive of procedural works temporal and dependent on being kept running. Both positions imply labor and cost that open licensing alone does not cover.

### *3.3. Reciprocity as a data structure*

Japanese digital humanities offers one format for returning readings to the record. The Center for Open Data in the Humanities (CODH) introduced "curation" into the ecosystem of the International Image Interoperability Framework (IIIF), defining it as a user-generated collection of whole or partial images drawn from multiple sources, typically organized by theme and optionally ordered (Kitamoto, Homma, and Saier 2018). Because a curation keeps order and per-image captions, it can store an exhibition as data. CODH's KaoKore dataset, built from expert-annotated crops of faces in Muromachi- and Edo-period works, illustrates the same structure feeding machine learning (Tian et al. 2020). It also exposes a limit of reciprocity, and its labels for gender and social status are categories chosen by annotators, while a returned reading still carries a taxonomy.

Building on these precedents, a reciprocal archive can be conceptualized as one that operates in two directions. Outward, it deposits the instruments that process its collection, including code, models, parameters and licenses, as holdings with their own provenance and versions. Inward, it takes the selections, crops, orderings and disagreements that users produce back into the record as citable data. Oizumi's CTG reconstructions follow this logic, adding versions of lost procedures beside the surviving originals. Commercial retrieval platforms, by contrast, typically keep both the model and the logs of use outside the institution.

## 4. Epistemic Friction in the Embedding Layer, 2020s

### *4.1. Commensurability as infrastructure*

CLIP (Contrastive Language-Image Pre-training) trains an image encoder and a text encoder contrastively so that matching image-caption pairs lie close together in a shared space; the original models learned from 400 million web pairs (Radford et al. 2021). The open LAION-5B dataset holds 5.85 billion pairs, of which 2.32 billion are English (Schuhmann et al. 2022). Pouget et al. (2024) report that the common practice of filtering such data to English pairs degrades cultural understanding, a loss that Western-centric benchmarks may overlook.

Japanese models appear to narrow the gap only partially. The rinna Japanese CLIP released in May 2022 was trained on Conceptual 12M with its captions machine-translated into Japanese (Sawada et al. 2024). Its vocabulary is Japanese, while the pairing of what an image shows with what a caption says about it derives from English-language web captioning. The pattern recurs in later releases. The LLM-jp CLIP models, for example, were trained on a Japanese machine translation of the English subset of ReLAION-5B (Sugiura et al. 2025). Localization at the level of translated tokens tends to leave the descriptive conventions of the source corpus largely intact. Many multilingual galleries, libraries, archives and museums (GLAM) outside the Anglophone center face a comparable trade-off between English-filtered models and translated captions.

Japan Search, the national metadata platform operated by NDL, launched officially on 25 August 2020 with more than 21 million records and a My Note function for annotated personal lists (National Diet Library 2020). In 2024 NDL staff presented its similar-image search, a multimodal search labeled "ViT-CLIP", combined with language detection and machine translation (Aoike 2024). The same presentation illustrated the problem these tools address. A query for 桜 returned 180,883 items, 櫻花 5,312 and "cherry blossoms" 12,643, a difference NDL attributes to the language of the metadata.

### *4.2. Allusion, interval and the surface of the image*

The three counts point to different cataloging histories. 桜 is the standard modern form, 櫻 is the older form of the same character, 櫻花 is also the usual term in Chinese, and the English count reflects records cataloged for an international audience. A retrieval layer designed to bridge those barriers tends to merge these histories into a single neighborhood, which can obscure at the interface level who described an item and in which script. The same asymmetry appears within a single record. ColBase's Japanese download record for Suzuki Harunobu's print gives the title 見立小野道風 with its quantity and format (*chūban nishiki-e*); the English record glosses the title as "Mitate (Parody) of Ono no Tofu (Famous calligrapher of the Heian period)" and leaves both fields blank (ColBase n.d.).

Allusive genres expose a second limit. In *mitate-e*, a contemporary scene is staged as a covert reference to a classical subject; some prints announce the reference in their titles, while others leave it for the viewer to decipher (JAANUS n.d.). Suzuki Harunobu's *Mitate Ono no Tōfū* carries no inscription. Its surface shows a young woman with a closed umbrella beneath a willow, watching two frogs; Japan Search's record explains that contemporaries would have recognized the Heian calligrapher Ono no Tōfū from the willow, frog, rain and umbrella motifs alone, with the woman standing in for him (Japan Search n.d.). The allusion operates through a learned motif cluster whose classical referent is not directly named or depicted as a literal scene. A contrastive objective rewards proximity between an image and a caption that describes it, and a caption-like description of this print names a woman, an umbrella and frogs. Similarity retrieval is therefore structurally inclined to group prints by their surface subject. This is a hypothesis about structure, which the article operationalizes as a falsifiable retrieval probe. Prints with expert-identified referents are queried against English-trained and Japanese-trained encoders, and the rank at which each referent appears is measured, with non-allusive prints of similar subjects as a control. A negative result would be equally informative, since high-ranked referents would show that the encoders had learned the motif conventions carrying the allusion, requiring the critique to be revised.

*Ma*, the spatio-temporal interval Pilgrim (1986) describes in Japanese visual arts, raises a related problem. An index of cropped canvases tends to flatten the pacing across a handscroll or print series, which CODH's ordered curations at least partly preserve. The flattening critique is therefore especially relevant when metadata languages are merged and when meaning relies on allusion or interval. However, it proves incomplete when it treats the model as the entire system. In Japan Search the model sits beside user-made annotated lists, and in CODH's platform beside curations that record human identifications that the model does not supply.

## 5. Curatorial Friction: A Framework from Japanese Precedents

Across different periods and institutional scales, these three historical sites each isolate a distinct layer of the curatorial dispositif (live coupling, institutional custody and vector retrieval), showing how issues often treated as technical limits of embeddings were already negotiated in exhibition formats and archival infrastructures. Taken together, they point to a framework of curatorial friction, built from two archival structures and one exhibition condition, seeking to keep irreducible divergence and the right of refusal operable.

The first structure is a non-alignment index. Parallel entry points keep disparities across modern forms, historical orthographies and translated tags visible as evidence of cataloging history, so that script and vocabulary variants are not merged into a single vector neighborhood. Machine-proposed neighbors can sit beside relations declared by catalogers or source communities, displaying their divergence as curatorial material. Glissant's (1997) defense of a right to opacity is pertinent here. Certain differences across scripts or allusive genres retain their interpretive force precisely when they remain legible as differences, without being collapsed into similarity scores.

The second structure is a versioned curation ledger, which brings the outward and inward movements of the reciprocal archive into one record. Outwardly, drawing on YCAM's open releases and Oizumi's reconstructions of CTG, the ledger deposits the model name, weight version, training-data provenance, query parameters and date as institutional holdings, turning a retrieved set into a citable state. Inwardly, extending CODH's IIIF curation format, it records user orderings, corrections, identifications of allusions and requests to withhold sensitive material, each with authorship and date, so that human readings and refusals accumulate alongside machine outputs without erasing earlier states. Refusal is logged as a valid outcome, and stewardship conditions remain attached to each item. The Japanese README distributed with ColBase downloads asks users not to harm the dignity of creators, donors or related communities, a request the English README omits (ColBase n.d.). The CARE Principles for Indigenous Data Governance give Indigenous Peoples authority to control data about them (Carroll et al. 2020). In Japan, Ainu Policy Promotion Act of 2019 recognizes the Ainu as an Indigenous people, and Japan Search aggregates Ainu objects and Edo-period paintings of Ainu people from ColBase. For depicted persons such as the JAFFE subjects, the same logic suggests a model of consent. Applied to the ledger, a withdrawal removes material from retrieval and display while the record keeps the fact of the decision and who made it. This extends the right to opacity from interpretation to consent, a question the JAFFE dispute left unresolved.

Both structures are completed by an exhibition condition of situated coupling. In gallery deployments, retrieval can be linked to slow visitor actions such as dwell time or spatial position, as at *Electromagica '69*, or handed to visitors as an operable kit, as Yamaguchi proposed after 1970. Either arrangement can preserve a margin of indeterminacy so that outputs remain history-dependent, with each resulting state logged back into the ledger. The framework also bears on where accountability resides once decisions are distributed between human judgment and model weights. Each displayed arrangement remains traceable to a model version, the curator who configured the query and the users whose readings or refusals shaped it.

Maintaining such friction costs staff labor, storage and energy, and it favors institutions that keep custody of their own infrastructure; an archive that rents retrieval from a proprietary provider may be unable to deposit the model at all. Technological sovereignty here depends largely on institutional custody of the instrument, since a Japanese-language model hosted remotely by a vendor offers little more archival control over weights and versions than an English one.

## 6. Conclusion

The genealogy traced here indicates that Japanese artists and institutions were designing exhibitions and archives as procedural arrangements of people and machines well before contemporary AI, under names such as *kankyō* and intermedia. For generative curation, this genealogy suggests a shift in how rigor is evaluated. Documenting the dispositif and making it reciprocal allows both the tools applied to a collection and the interpretations users generate to become part of what the institution preserves.

Some operations resist formalization, such as decisions about consent and harm, which the JAFFE controversy shows can be disputed even among critics, depending on responsibility toward specific persons. Care for fragile objects and for the communities attached to them, along with institutional accountability when a retrieval result causes offense, involves judgments that exceed automated procedures. A reciprocal archive can record who made those decisions and keep them open to dispute. Beyond contextual judgments, tracking how these systems operate over time raises a parallel question of duration and format. ICC's annually renewed Open Space suggests treating each period of a continuously generated exhibition as a documented version, with explicit decisions about which versions to keep. In 1969 Yamaguchi proposed treating a building as a magazine, which made the format itself the curatorial object, and the embedding layer can be approached in comparable terms. Further work could run the *mitate-e* probe and examine how users of Japan Search and CODH's tools curate in practice.